\documentclass[aps,prb,twocolumn,superscriptaddress,floatfix,nofootinbib]{revtex4-2}

\usepackage{amsmath}
\usepackage{amssymb}
\usepackage{bm}
\usepackage{graphicx}
\usepackage{xcolor}
\usepackage{siunitx}
\usepackage{booktabs}
\usepackage[colorlinks=true,allcolors=blue]{hyperref}
\usepackage{subcaption}
\usepackage[export]{adjustbox} 

\begin{document}

\title{Hinow--Redfield Quantum Dynamics of Microtubules}

\author{Mohana Priya Thinesh Kumar}
\affiliation{Department of Physics, Indian Institute of Technology (Indian School of Mines), Dhanbad 826004, Jharkhand, India}

\author{Parul Raghuvanshi}
\affiliation{Department of Electronics and Communication Engineering, Indian Institute of Technology Roorkee, Roorkee 247667, India}

\author{Akshaya Bhagavatula}
\affiliation{Department of Electronics and Communication Engineering, Indian Institute of Technology Roorkee, Roorkee 247667, India}

\author{Vishvendra S. Poonia}
\thanks{Corresponding author}
\email{vishvendra@ece.iitr.ac.in}
\affiliation{Department of Electronics and Communication Engineering, Indian Institute of Technology Roorkee, Roorkee 247667, India}

\begin{abstract}
Previous experimental studies have shown the possibility of quantum spin dynamics influencing microtubule polymerization, particularly through the hyperfine interaction of magnesium, where the magnetically active isotope $^{25}\mathrm{Mg}$ has been reported to give a higher microtubule yield than the spin-inactive isotopes under a weak applied magnetic field. We present a computational model relying on the continuous Hinow model and a Redfield relaxation operator to reproduce this finding qualitatively. This more detailed breakdown of the underlying chemical and biological reactions makes the model more mechanistically resolved than an overly simplified description, capturing where in the assembly process the isotope effect acts rather than only its final magnitude.
\end{abstract}

\maketitle

\section{Introduction}\label{sec:intro}

Microtubules are small but essential components of the cellular cytoskeleton. They help give cells their shape, organize their internal contents, and provide the tracks along which proteins, vesicles, and organelles are transported. Built from $\alpha\beta$-tubulin dimers, these hollow polymers also form the mitotic spindle and maintain the long axons and dendrites of neurons \cite{brouhard2018,gudimchuk2021,akhmanova2022}. In this sense, microtubules help keep living cells structurally and functionally organized.

What makes microtubules especially interesting is that they do not remain at a fixed length. They repeatedly switch between growth and rapid shrinkage, a behavior known as dynamic instability \cite{mitchison1984,desai1997}. These transitions allow the cytoskeleton to reorganize quickly during cell division, migration, development, and neuronal remodeling.

This combination of structural importance and rapid dynamics places microtubules at the center of both cancer and brain research. Cancer cells require a functional microtubule spindle to complete mitosis. Drugs such as paclitaxel suppress spindle-microtubule dynamics and block cell division, making microtubules major targets of anticancer therapy \cite{jordan1993,derry1995}. In neurons, microtubules maintain axons and dendrites and support long-distance intracellular transport. Disruption of the tau--microtubule system is associated with axonal failure and synaptic damage in Alzheimer's disease and related tauopathies \cite{zempel2010}. Brain-penetrant microtubule stabilizers have consequently been studied as possible tools for restoring axonal structure and protecting cognition \cite{brunden2010}.

An additional question has emerged from studies of weak magnetic fields and magnetic isotopes. These studies suggest that some biological reactions may be influenced through the radical-pair mechanism (RPM), in which electron and nuclear spins alter spin-selective chemical yields \cite{steiner1989,timmel1998,hore2016,hore2020}. The best-developed RPM biological application is light-dependent magnetoreception. Magnetically sensitive radical-pair photochemistry has been measured in avian cryptochrome 4, and cryptochrome-dependent magnetic responses have also been studied in the \emph{Drosophila} circadian clock \cite{xu2021,yoshii2009}.

Earlier theoretical work connected radical-pair yields to microtubule density \cite{zadeh2022}. More recently, controlled experiments found that a magnetic field selectively enhanced tubulin polymerization with spin-active ${}^{25}\mathrm{Mg}$, whereas ${}^{24}\mathrm{Mg}$ and ${}^{26}\mathrm{Mg}$ have zero nuclear spin didn't show the same pattern \cite{zadeh2026}. These findings motivate a model that can follow the influence of spin dynamics through the full time-dependent microtubule assembly process.The experiment does not by itself identify the radicals or the microtubule rate affected by their spin dynamics.
Here, we couple a Redfield description of an open radical pair to the continuous Hinow model in an attempt to describe the results. The central hypothesis is explicit: the radical-pair triplet yield modifies the speed of the GTP-hydrolysis front. The model then predicts how this microscopic change propagates through cap loss, catastrophe, rescue, and the final polymerized yield.

The paper is organized as follows. Section~\ref{sec:microtubule-dynamics} explains the biological basis of microtubule growth, cap loss, catastrophe, and rescue. Section~\ref{sec:radical-pair} introduces the RPM and singlet--triplet mixing. Section~\ref{sec:hinow-model} presents the continuous Hinow equations, while Sec.~\ref{sec:redfield} describes Redfield relaxation, chemical recombination, and the spin-to-hydrolysis coupling. Sections~\ref{sec:results} and \ref{sec:discussion} present the coupled-model predictions and their biological significance.

\begin{figure*}[t]
    \centering
    \includegraphics[width=0.96\textwidth]{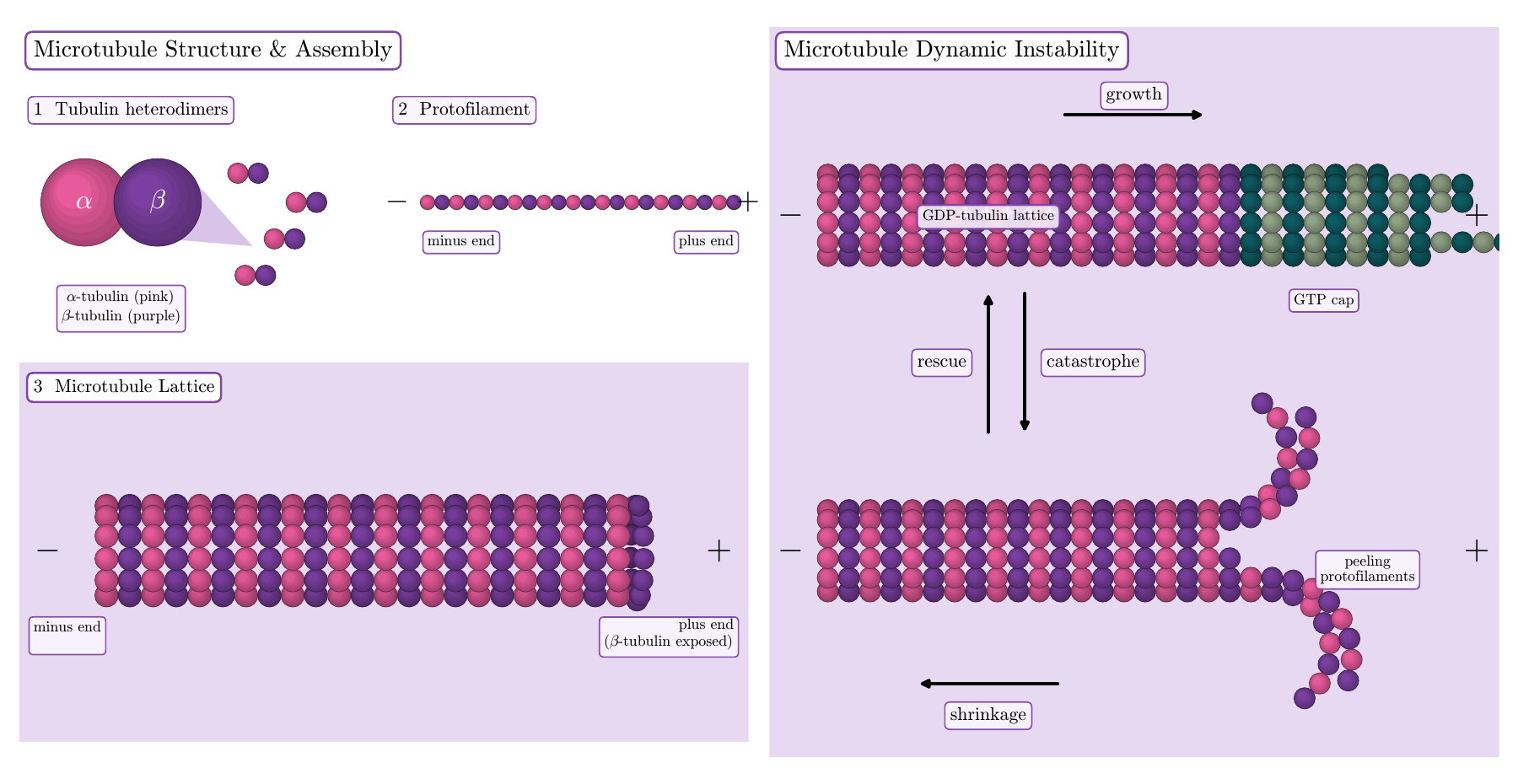} 
    \caption{Microtubule structure and dynamic instability.
\textbf{Left:} (1) $\alpha\beta$-tubulin heterodimers assemble into (2) a protofilament with  $\beta$-tubulin at the plus end. Protofilaments, then come together to form the (3) hollow microtubule lattice
\textbf{Right:} A growing microtubule is stabilised by a GTP-tubulin cap (teal and sage) at its plus end, above a GDP-tubulin lattice (pink and purple). Loss of the cap (catastrophe) allows protofilaments to peel outwards and the filament shrinks rapidly;
Pink: $\alpha$-tubulin; purple: $\beta$-tubulin. Schematics only.}
    \label{fig:Basic_Understanding}
\end{figure*}

\section{Microtubule dynamics}\label{sec:microtubule-dynamics}

The basic building block of a microtubule is the tubulin dimer. Each dimer contains one $\alpha$-tubulin protein and one $\beta$-tubulin protein. The two proteins bind in a fixed orientation, giving the dimer a direction. Tubulin dimers then join end to end to form protofilaments. In most cells, 13 protofilaments associate side by side and close into a hollow cylindrical tube \cite{brouhard2018,gudimchuk2021}.

Tubulin binds the nucleotide guanosine triphosphate (GTP). The GTP bound to $\alpha$-tubulin remains in place and is not normally hydrolyzed during assembly. In contrast, the exchangeable GTP bound to $\beta$-tubulin is converted into guanosine diphosphate (GDP). Much of the microtubule wall therefore contains GDP-bound tubulin (the GDP core), while a growing end contains a region enriched in newly added GTP-bound tubulin. This region is commonly called the GTP cap \cite{brouhard2018,lafrance2022}.

The nucleotide state changes the preferred shape of tubulin. GTP-bound tubulin fits relatively well into the nearly straight microtubule wall. GDP-bound tubulin is less stable in this arrangement and tends to curve outward. The surrounding lattice can hold GDP-bound dimers in a strained, nearly straight form while the end remains protected by a sufficiently stable cap. The GTP cap is therefore not a separate physical lid. It is a changing region whose size is set by the competition between tubulin addition, GTP hydrolysis, and subunit loss \cite{brouhard2018,gudimchuk2021}.

This competition produces three principal behaviors:
\begin{enumerate}
    \item \textbf{Growth:} GTP-bound tubulin arrives and attaches faster than the stabilizing end region is lost. The cap is maintained, and the microtubule becomes longer.

    \item \textbf{Catastrophe:} Tubulin addition slows or hydrolysis catches up with the growing end. When the stabilizing cap is lost, GDP-rich protofilaments bend and peel away from the wall, and the microtubule begins to shrink rapidly.

    \item \textbf{Rescue:} A shrinking microtubule stops shortening and begins to grow again. Rescue can occur when GTP-bound tubulin is added and cap is restored.
\end{enumerate}

\textit{Role of magnesium.} At the exchangeable site of $\beta$-tubulin, Mg$^{2+}$ coordinates the GTP phosphates, helps balance the negative charge of GTP$^{4-}$, and supports nucleotide binding and hydrolysis. By influencing these processes, or through its presence or absence, magnesium can alter nucleation, polymerization, and cap lifetime. It can therefore affect cap formation and loss, potentially linking isotope-sensitive spin chemistry to microtubule dynamics \cite{huang1985,grover1994,zadeh2026}.

Catastrophe and rescue are not determined by a single event. Their probabilities depend on the concentration of free tubulin, the rate of GTP hydrolysis, the structure of the microtubule end, mechanical forces, and microtubule-associated proteins. In neurons, these regulatory factors allow selected regions of an axon or dendrite to remodel in response to local signals \cite{gudimchuk2021,akhmanova2022}. A continuous population model is useful because it resolves these changing filament states rather than replacing them with one bulk rate.

\section{Radical-pair mechanism}\label{sec:radical-pair}

A radical is an atom or molecule with an unpaired electron. A radical pair contains two such radicals that are formed together or encounter one another during a reaction. For example, an excited donor molecule may transfer an electron to an acceptor. The donor then lacks one electron and the acceptor has gained one, leaving one unpaired electron on each molecule \cite{steiner1989,hore2020}.

An electron has an intrinsic angular momentum called spin. Along a chosen direction, its state is commonly written as spin up, $\lvert\uparrow\rangle$, or spin down, $\lvert\downarrow\rangle$. Two electrons therefore have four product states,
\begin{equation}
\lvert\uparrow\uparrow\rangle,\qquad
\lvert\uparrow\downarrow\rangle,\qquad
\lvert\downarrow\uparrow\rangle,\qquad
\lvert\downarrow\downarrow\rangle.
\end{equation}
These states are more usefully grouped into one singlet state and three triplet states:
\begin{align}
\lvert S\rangle&=\frac{\lvert\uparrow\downarrow\rangle-\lvert\downarrow\uparrow\rangle}{\sqrt{2}},\\
\lvert T_0\rangle&=\frac{\lvert\uparrow\downarrow\rangle+\lvert\downarrow\uparrow\rangle}{\sqrt{2}},\quad
\lvert T_+\rangle=\lvert\uparrow\uparrow\rangle,\quad
\lvert T_-\rangle=\lvert\downarrow\downarrow\rangle.
\end{align}
The singlet has total electron spin zero, whereas each triplet has total spin one. While the radicals remain spin-correlated, the pair can change between singlet and triplet character. Hyperfine interactions between electron and nuclear spins drive this mixing, and the electron Zeeman interaction allows an applied magnetic field to change it \cite{steiner1989,timmel1998,hore2016}.

The quantum-spin effect can be small in energy but still important because it acts at a chemical branch point. The singlet or triplet character of the pair when the radicals react changes the probability of following one pathway rather than another. A small spin-dependent bias, repeated across many radical pairs, can therefore alter the product yield and influence the later steps of the biological reaction \cite{steiner1989,timmel1998,hore2020}.

Nuclear spin provides a direct test of this mechanism. In Sec.~\ref{sec:results}, we consider isotopes of magnesium. Natural magnesium contains the stable isotopes ${}^{24}\mathrm{Mg}$, ${}^{25}\mathrm{Mg}$, and ${}^{26}\mathrm{Mg}$. Only ${}^{25}\mathrm{Mg}$ has nonzero nuclear spin, $I=5/2$; the other two isotopes have $I=0$. Replacing a spin-zero isotope with ${}^{25}\mathrm{Mg}$ changes the hyperfine interaction without changing the element's ordinary chemistry. Comparisons among these isotopes can therefore reveal a nuclear-spin contribution \cite{buchachenko2005,crotty2012,zadeh2023,zadeh2026}.

\begin{figure*}[t]
    \centering
    \includegraphics[width=0.96\textwidth]{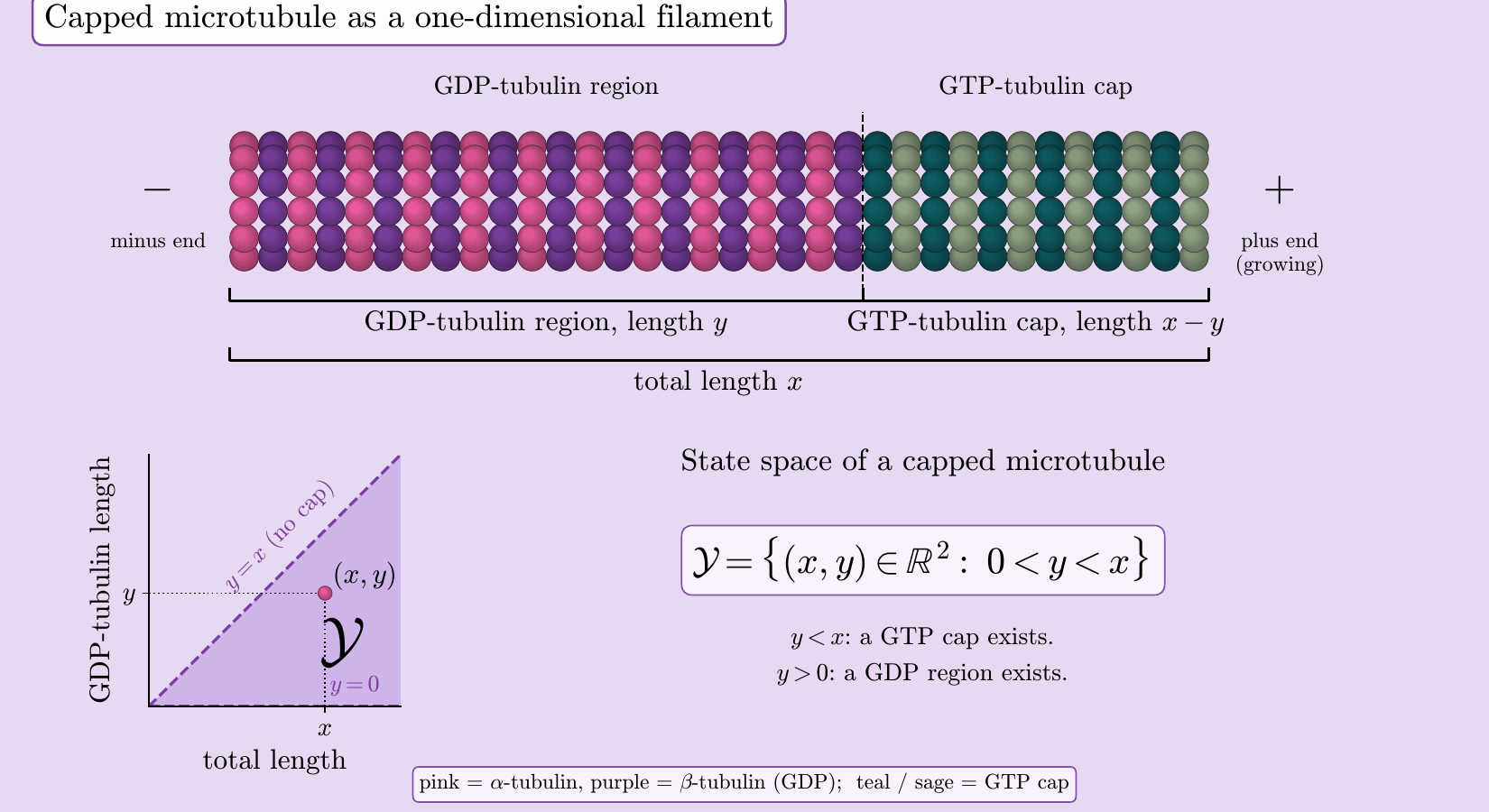} 
    \caption{Microtubule model and its state space. Each microtubule is represented as a one-dimensional filament of total length $x$, comprising a GDP-tubulin region of length $y$ (pink and purple) and a GTP-tubulin cap of length $x-y$ (teal and sage) at the growing plus end. Schematics only}
    \label{fig:HinowModelVisualisation}
\end{figure*}

\section{Hinow continuous model}\label{sec:hinow-model}

The Hinow--Rezania--Tuszy\'nski continuous model describes a population of microtubules while accounting for growth, catastrophe, rescue, nucleation, and tubulin recycling \cite{hinow2009}. Unlike a bulk kinetic equation, it follows both microtubule length and the internal position of the GTP-hydrolysis front. The full derivation, conservation laws, characteristic flows, and boundary conditions are provided in Supplementary Material, Sec.~S1.

\subsection{Model variables}

Each microtubule is treated as a one-dimensional object of total length $x$. It contains a GDP-tubulin region of length $y$ and a GTP-tubulin cap of length $x-y$ at the growing plus end. A capped microtubule therefore lies in the state space
\begin{equation}
\mathcal{Y}=\{(x,y):0<y<x\}.
\end{equation}
The boundary $y=x$ represents complete loss of the GTP cap. Four variables describe the system:
\begin{enumerate}
    \item $u(x,y,t)$ is the density of capped microtubules with total length $x$ and GDP-domain length $y$.
    \item $v(x,t)$ is the density of uncapped GDP-microtubules undergoing rapid shrinkage.
    \item $p(t)$ is the concentration of free GTP-bound tubulin available for assembly.
    \item $q(t)$ is the concentration of free GDP-bound tubulin, which must be recycled before polymerizing again.
\end{enumerate}

\subsection{Final model equations}
\begin{table}[t]
\caption{Parameters of the continuous microtubule model and its coupling to the spin model.}
\label{tab:parameters}
\centering
\footnotesize
\begin{tabular}{cl}
\toprule
Parameter & Meaning \\
\midrule
$\alpha$ & Tubulin-association coefficient \\
$\beta$ & Loss speed of GTP-tubulin \\
$\gamma_0$ & Reference hydrolysis-front speed \\
$\delta$ & Rapid shrinkage speed \\
$\mu$ & Nucleation-rate constant \\
$n$ & Order of the nucleation process \\
$\kappa$ & GDP-to-GTP recycling rate \\
$\lambda$ & Rescue-rate coefficient \\
$m$ & Spin-to-hydrolysis coupling exponent \\
$\psi(x)$ & Nucleated-length distribution \\
\bottomrule
\end{tabular}
\end{table}

The total microtubule length changes at speed $\alpha p(t)-\beta$, while the GDP domain advances through hydrolysis at speed $\gamma$. The cap-length rate is therefore
\begin{equation}\label{eq:cap-rate}
R(t)=\alpha p(t)-\beta-\gamma.
\end{equation}
When $R(t)>0$, the cap tends to grow and rescue is possible. When $R(t)<0$, the cap shortens and capped microtubules can reach $y=x$ and undergo catastrophe. The coupled equations are
\begin{equation}
\frac{\partial u}{\partial t}
+\bigl(\alpha p(t)-\beta\bigr)\frac{\partial u}{\partial x}
+\gamma\frac{\partial u}{\partial y}=0,
\label{eq:hinow-u}
\end{equation}
\begin{equation}
\frac{\partial v}{\partial t}-\delta\frac{\partial v}{\partial x}=
\begin{cases}
-R(t)u(x,x,t),&R(t)<0,\\
-\lambda v(x,t),&R(t)>0,
\end{cases}
\label{eq:hinow-v}
\end{equation}
\begin{equation}
\frac{\mathrm{d}q}{\mathrm{d}t}
=\delta\int_0^\infty v(x,t)\,\mathrm{d}x-\kappa q(t),
\label{eq:hinow-q}
\end{equation}
\begin{align}
\frac{\mathrm{d}p}{\mathrm{d}t}
={}&-\bigl(\alpha p(t)-\beta\bigr)
\int_0^\infty\!\int_0^x u(x,y,t)\,\mathrm{d}y\,\mathrm{d}x
\nonumber\\
&+\kappa q(t)-\mu p^n(t).
\label{eq:hinow-p}
\end{align}

The nucleation and rescue boundary conditions follow Hinow \emph{et al.}~\cite{hinow2009} and are stated explicitly in Supplementary Material, Sec.~S1.

\section{Redfield relaxation operator}\label{sec:redfield}

The spin dynamics of a radical pair is not isolated from its surroundings. Molecular motion, collisions, and changes in the local magnetic environment produce random fluctuations in the spin Hamiltonian. Redfield theory provides a practical way to include the resulting relaxation and loss of spin coherence \cite{luo2022,fay2019}.

Starting from the Schr\"odinger equation, the Hamiltonian is separated into a static part and a weak time-dependent perturbation,
\begin{equation}\label{eq:redfield-hamiltonian-split}
H(t)=H_0+H_1(t),\qquad \langle H_1(t)\rangle=0,
\end{equation}
where $H_0$ generates coherent spin evolution and $H_1(t)$ represents environmental fluctuations. Transforming to the interaction picture and applying the second-order Born and Markov approximations gives the ensemble-averaged master equation. The complete derivation, relaxation tensor, and vectorization convention are given in Supplementary Material, Sec.~S2.

Using units with $\hbar=1$, the time-integral form is
\begin{align}\label{eq:redfield-integral-master}
\frac{\mathrm{d}\rho}{\mathrm{d}t}={}&-i[H_0,\rho]
-\int_0^\infty\!\mathrm{d}\tau\,
\Big\langle\big[H_1(t),
\big[\widetilde H_1(t-\tau),\rho(t)\big]\big]\Big\rangle,\\[-1mm]
&\widetilde H_1(t-\tau)=e^{-iH_0\tau}H_1(t-\tau)e^{iH_0\tau}.
\nonumber
\end{align}
The first term describes coherent evolution under $H_0$. The double commutator compares the environmental perturbation at the present time with that at the earlier time $t-\tau$. It therefore measures how fluctuations disturb the spin state and produce relaxation. Under the Markov approximation, the environmental correlation time is short enough that the upper limit can be extended to infinity \cite{kattnig2016,fay2019}.

The integral is collected into the Redfield relaxation operator $\mathcal{R}$. Spin-selective chemical recombination as done in \cite{zadeh2026} is included separately through the Haberkorn operator $\mathcal{K}$, giving \cite{haberkorn1976,tiersch2012}
\begin{equation}\label{eq:redfield-master}
\frac{\mathrm{d}\rho}{\mathrm{d}t}=-i[H_0,\rho]-\mathcal{K}\rho-\mathcal{R}\rho.
\end{equation}

\subsection{Liouvillian and triplet yield}

After vectorization, define $\widehat L=i\widehat H+\widehat K+\widehat R$. The time-integrated density matrix obeys
\begin{equation}\label{eq:redfield-integrated-density}
\widehat L\,\lvert\overline\rho\rangle\rangle=\lvert\rho(0)\rangle\rangle,
\qquad \overline\rho=\int_0^\infty\rho(t)\,\mathrm{d}t,
\end{equation}
and the triplet reaction yield is
\begin{equation}\label{eq:redfield-yield}
\boxed{\Phi_T(B_0,I)=k_T\operatorname{Re}
\operatorname{Tr}\!\left[P_T\overline\rho(B_0,I)\right]}.
\end{equation}
Here, $P_T$ projects onto the triplet subspace and $k_T$ is the triplet recombination rate. The integrated density matrix contains the total singlet and triplet populations accumulated before recombination. Redfield theory makes the relaxation assumptions visible and computationally tractable.

\subsection{Spin-to-microtubule coupling}
A phenomenological connection between radical-pair spin dynamics and microtubule kinetics has previously been introduced in the context of magnetic isotope effects. In particular, Zadeh-Haghighi \emph{et al.}~\cite{zadeh2026} incorporated radical-pair effects into a classical microtubule model by modulating the effective depolymerization rate in proportion to the relative triplet yield. This coupling was motivated by the established role of Mg-dependent GTP hydrolysis and GTP-cap loss in regulating microtubule depolymerization, while the microscopic radical chemistry was left unspecified.

Our approach follows the same phenomenological principle of allowing spin-dependent reaction yields to influence a coarse-grained microtubule kinetic parameter, but introduces a more explicit mechanistic intermediate. Rather than directly modifying the depolymerization rate, we couple the triplet yield to the effective GTP-hydrolysis-front velocity,
\begin{equation}\label{eq:quantum-gamma}
\gamma(B_0,I)=\gamma_0
\left[\frac{\Phi_T(B_0,I)}{\Phi_{T,\mathrm{ref}}}\right]^m .
\end{equation}
The resulting change in $\gamma$ modifies the GTP-cap growth rate $R=\alpha p-\beta-\gamma$, and consequently affects cap lifetime, catastrophe dynamics, and the overall polymerization state. Equation~\eqref{eq:quantum-gamma} is therefore a phenomenological spin-to-hydrolysis coupling rather than a microscopic biochemical law. 
\paragraph{Rationale for the hydrolysis-front coupling.}
At the exchangeable site of $\beta$-tubulin, Mg$^{2+}$ coordinates the phosphate groups of GTP and is required for nucleotide binding and for GTP-dependent assembly~\cite{huang1985,grover1994}. Hydrolysis of this nucleotide after incorporation converts the GTP cap into a GDP lattice~\cite{carlier1981}, so the hydrolysis-front speed $\gamma$ sets cap lifetime and, through it, catastrophe timing~\cite{brouhard2018,lafrance2022}. Mg$^{2+}$ is the species whose isotope is varied experimentally~\cite{zadeh2026}, and its direct role in nucleotide chemistry makes cap lifetime a mechanistically motivated, though not unique, point of action. (Magnetic isotope effects of Mg$^{2+}$ have been reported in other phosphoryl-transfer reactions~\cite{buchachenko2005}, but this finding has been contested~\cite{crotty2012}. We therefore treat the radical-pair interpretation as a working hypothesis rather than an established fact.)

Bulk optical density alone cannot distinguish a depolymerization-mediated effect~\cite{zadeh2026} from a hydrolysis-mediated one, since both modify the plateau. The model thus turns a modeling choice into a testable prediction.

The authors would like to note that no direct microscopic law relates the triplet yield to $\gamma$, and its phenomenological connection. We therefore adopt the lowest-order dependence on the relative yield, Eq.~\eqref{eq:quantum-gamma} with $m=1$, and regard $m$ as a phenomenological exponent, not a derived quantity.

\section{Results}\label{sec:results}

\begin{figure*}[t]
    \centering
    \begin{subfigure}[t]{0.48\textwidth}
        \centering
        \includegraphics[width=\textwidth, valign=t]{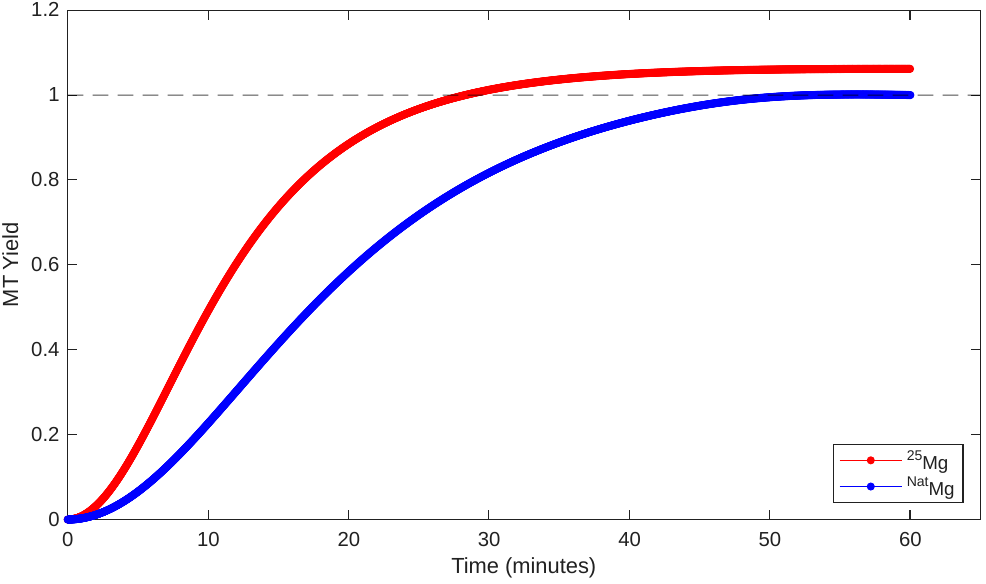}
        \caption{Time-dependent microtubule polymerization from the coupled Hinow--Redfield model, showing enhanced polymerization for the magnetically active isotope ($^{25}$Mg) relative to natural-abundance magnesium (NatMg, modeled as $10\%\ ^{25}\mathrm{Mg} + 90\%$ spin-inactive Mg, the latter representing the combined $^{24}\mathrm{Mg}$/$^{26}\mathrm{Mg}$ fraction since both have $I=0$ and are treated as dynamically equivalent, following the isotope abundances reported in \cite{zadeh2026}), persisting even at weak field strengths comparable to the geomagnetic field (GMF). Detailed information of the parameters used are provided in the Supplementary Material, Sec S3.}
        \label{fig:time_dep_polymerization}
    \end{subfigure}
    \hfill
    \begin{subfigure}[t]{0.48\textwidth}
        \centering
        \includegraphics[width=\textwidth, valign=t]{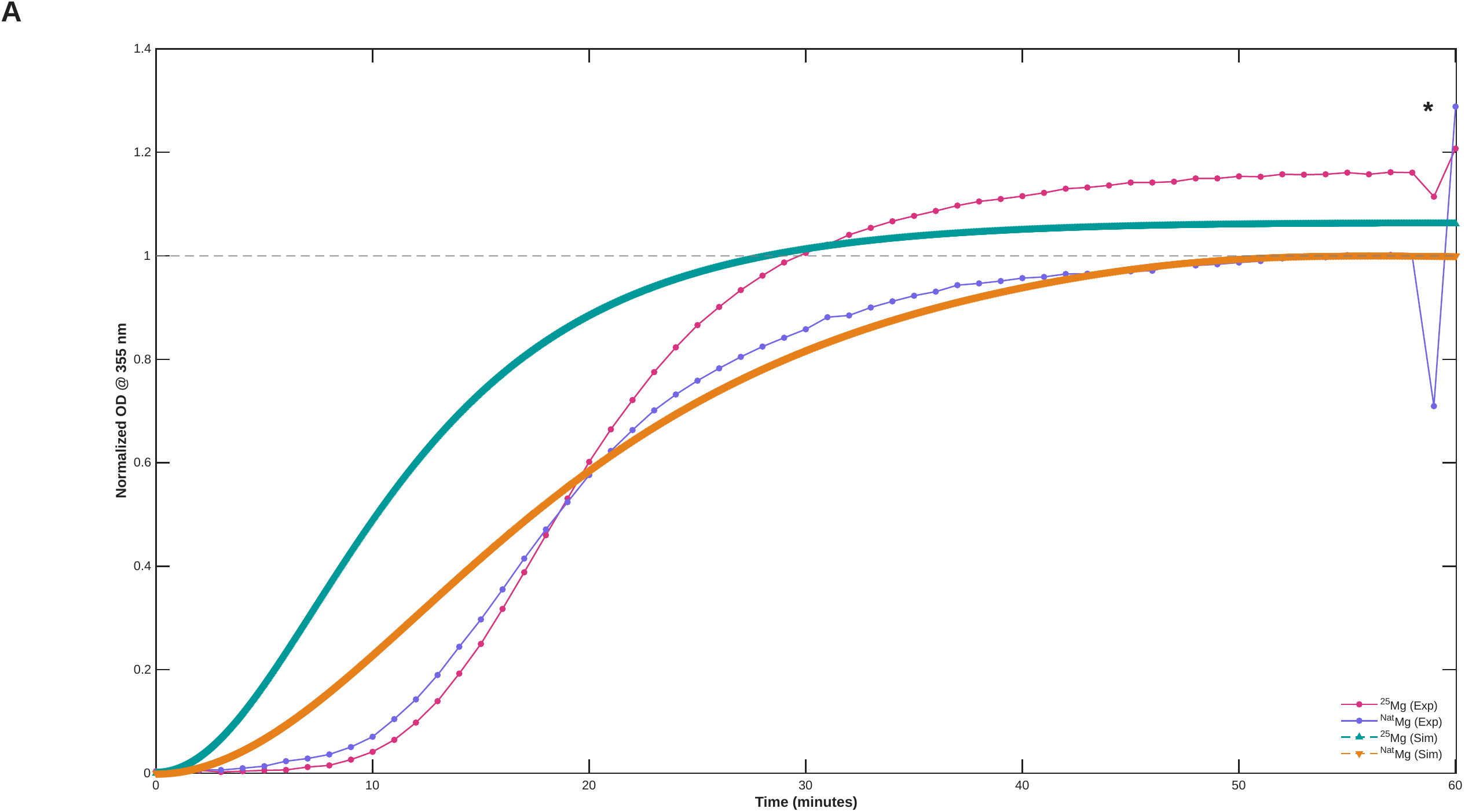}
        \caption{Comparison of the experimental trajectories with the corresponding predictions of the coupled Hinow--Redfield model. The model qualitatively reproduces the experimentally \cite{zadeh2026} observed ordering of the polymerization response, with the $^{25}\mathrm{Mg}$ condition yielding a higher polymerized fraction than natural Mg. Deviations in the early-time kinetics reflect limitations of the present coarse-grained coupling. Further quantitative agreement may be achieved through systematic optimization of the coupled kinetic and spin-dynamical parameters.}
        \label{fig:second_panel}
    \end{subfigure}
    \caption{Microtubule polymerization behavior under varying isotope configurations and magnetic field conditions.}
    \label{fig:polymerization_overview}
\end{figure*}

The coupled model produces a sigmoidal polymerization curve. The initial lag is controlled mainly by nucleation, the steep region by cap-supported elongation, and the plateau by the balance among free-tubulin depletion, depolymerization, rescue, and recycling. This is more informative than a two-state kinetic fit because the same output follows from a changing distribution of capped and uncapped filament lengths \cite{hinow2009}.

Introducing Eq.~\eqref{eq:quantum-gamma} gives a larger polymerized yield for ${}^{25}\mathrm{Mg}$ than for natural magnesium under the modeled weak-field conditions, which qualitatively agrees with the experimental readouts reported by Zadeh-Haghighi \emph{et al.}~\cite{zadeh2026}. The Redfield term is essential because it provides a microscopic description of environmental spin relaxation beyond the chemical recombination represented by the Haberkorn operator. Hyperfine and Zeeman interactions generate coherent singlet--triplet mixing, while the Redfield relaxation operator accounts for the loss and redistribution of spin coherence caused by fluctuating environmental interactions. In contrast, a Haberkorn-only formulation describes singlet and triplet recombination but does not explicitly resolve this frequency-dependent environmental relaxation \cite{kattnig2016,fay2019}.

Figure~\ref{fig:time_dep_polymerization} shows the simulated polymerization curves, with $^{25}\mathrm{Mg}$ exhibiting a higher polymerized yield than natural Mg. Figure~\ref{fig:second_panel} compares these curves with the experimental trajectories presented in ~\cite{zadeh2026}. The model qualitatively reproduces the observed ordering of the two conditions, supporting the proposed phenomenological connection between spin-dependent reaction dynamics and microtubule hydrolysis kinetics. The simulated and experimental trajectories deviate most during the early-time regime. Systematic parameter optimization constrained by independent experimental measurements may improve the quantitative agreement in future refinements.Such an extensive parameter search was not performed here because of the computational cost associated with the coupled model and is therefore left for future refinement.

\section{Discussion}\label{sec:discussion}

The main contribution of this work is a testable, dynamic, and improvable bridge between spin chemistry and dynamic microtubule assembly. Previous models mapped a radical-pair yield onto a single effective microtubule rate \cite{zadeh2022,zadeh2026}. The present framework maps it onto the GTP-hydrolysis front of a population model that explicitly contains cap loss, catastrophe, rescue, length distributions, and tubulin recycling. It can therefore predict not only whether the final polymerized mass changes, but also when during assembly the isotope effect appears and which dynamic-instability observables should change.

The recent isotope experiment is important because the response depended on both nuclear spin and applied field after controls for pH, temperature, isotope mass, field variation, and paramagnetic impurities \cite{zadeh2026}. Even so, direct detection of the radical intermediate is required. Electron-paramagnetic-resonance measurements during assembly, dark and deoxygenated controls, and separate ${}^{24}\mathrm{Mg}$, ${}^{25}\mathrm{Mg}$, and ${}^{26}\mathrm{Mg}$ time courses would provide stronger tests.

Parameter identifiability is a major direction in which this work can be extended. The Hinow model contains growth, loss, hydrolysis, shrinkage, rescue, recycling, and nucleation parameters, while the spin model adds hyperfine couplings, correlation times, relaxation strengths, and reaction rates. Different parameter sets can reproduce a similar sigmoid. Calibration should therefore use complete polymerization curves at several fields and isotope enrichments. Independent measurements of growth and shrinkage velocities, catastrophe and rescue frequencies, and cap size would constrain the biological parameters before fitting the spin sector. Further experiments and greater computational rigor will help extend the model. The code we used is available upon reasonable request.

Redfield theory is valuable because it derives environmental spin relaxation from molecular correlation functions and incorporates coherent spin evolution, recombination, and environmental relaxation within a common master equation \cite{kattnig2016,fay2019}. Unlike a generic Haberkorn description, the Redfield operator retains the frequency dependence of environmental fluctuations through the spectral density, allowing relaxation to depend on the bath correlation time rather than being absorbed into a single phenomenological rate. This provides an efficient short-memory framework for coupling to the Hinow equations.

The approach is nevertheless limited by its Markov approximation. Nakajima--Zwanzig or stochastic-Liouville approaches retain explicit memory and therefore provide a natural extension beyond the Redfield regime \cite{fay2019}. Comparing these descriptions across bath correlation times will test whether the predicted isotope and field responses are robust or whether protein and solvent memory contributes appreciably to the signal.

The model makes a useful discriminating prediction: a spin-dependent change in hydrolysis rate should alter cap lifetime and catastrophe timing before it changes the plateau \cite{brouhard2018,lafrance2022}. A mechanism acting mainly through depolymerization or nucleation would produce a different transient signature. Time-resolved microscopy combined with bulk optical-density measurements can therefore test where the magnetic-isotope effect enters the microtubule cycle.

Everything being said, as mentioned before, the chemical identity of the radicals, the site at which they form, and the electron-transfer step that generates them remain open, and answering them requires further experiments. A mechanistically resolved model can nevertheless narrow the search. 

In summary, the Hinow--Redfield framework converts a magnetic-isotope effect into mechanistic predictions for an evolving cytoskeletal polymer. It provides a controlled way to determine whether known spin chemistry can measurably perturb GTP-dependent assembly. Joint tests of isotope, field, time dependence, and environmental memory can now falsify or refine that connection.

\begin{acknowledgments}
The authors thank Dr.~Vahid Rezania, Dr.~Jack Tuszy\'nski, and Dr.~Peter Hinow for assistance with the Hinow continuous-model code. We also thank Mr.~Ashuthosh Tripathi for the radical-pair simulation code and MATLAB guidance. 
\end{acknowledgments}

\bibliography{refs}

@article{mitchison1984,
  author = {Mitchison, T. and Kirschner, M.},
  title = {Dynamic instability of microtubule growth},
  journal = {Nature},
  volume = {312},
  pages = {237--242},
  year = {1984},
  doi = {10.1038/312237a0}
}

@article{desai1997,
  author = {Desai, A. and Mitchison, T. J.},
  title = {Microtubule polymerization dynamics},
  journal = {Annu. Rev. Cell Dev. Biol.},
  volume = {13},
  pages = {83--117},
  year = {1997},
  doi = {10.1146/annurev.cellbio.13.1.83}
}

@article{brouhard2018,
  author = {Brouhard, G. J. and Rice, L. M.},
  title = {Microtubule dynamics: An interplay of biochemistry and mechanics},
  journal = {Nat. Rev. Mol. Cell Biol.},
  volume = {19},
  pages = {451--463},
  year = {2018},
  doi = {10.1038/s41580-018-0009-y}
}

@article{gudimchuk2021,
  author = {Gudimchuk, N. B. and McIntosh, J. R.},
  title = {Regulation of microtubule dynamics, mechanics and function through the growing tip},
  journal = {Nat. Rev. Mol. Cell Biol.},
  volume = {22},
  pages = {777--795},
  year = {2021},
  doi = {10.1038/s41580-021-00399-x}
}

@article{akhmanova2022,
  author = {Akhmanova, A. and Kapitein, L. C.},
  title = {Mechanisms of microtubule organization in differentiated animal cells},
  journal = {Nat. Rev. Mol. Cell Biol.},
  volume = {23},
  pages = {541--558},
  year = {2022},
  doi = {10.1038/s41580-022-00473-y}
}

@article{lafrance2022,
  author = {LaFrance, B. J. and Roostalu, J. and Henkin, G. and Greber, B. J. and Zhang, R. and Normanno, D. and McCollum, C. O. and Surrey, T. and Nogales, E.},
  title = {Structural transitions in the {GTP} cap visualized by cryo-electron microscopy of catalytically inactive microtubules},
  journal = {Proc. Natl. Acad. Sci. U.S.A.},
  volume = {119},
  pages = {e2114994119},
  year = {2022},
  doi = {10.1073/pnas.2114994119}
}

@article{hinow2009,
  author = {Hinow, P. and Rezania, V. and Tuszy\'nski, J. A.},
  title = {Continuous model for microtubule dynamics with catastrophe, rescue, and nucleation processes},
  journal = {Phys. Rev. E},
  volume = {80},
  pages = {031904},
  year = {2009},
  doi = {10.1103/PhysRevE.80.031904}
}

@article{steiner1989,
  author = {Steiner, U. E. and Ulrich, T.},
  title = {Magnetic field effects in chemical kinetics and related phenomena},
  journal = {Chem. Rev.},
  volume = {89},
  pages = {51--147},
  year = {1989},
  doi = {10.1021/cr00091a003}
}

@article{hore2016,
  author = {Hore, P. J. and Mouritsen, H.},
  title = {The radical-pair mechanism of magnetoreception},
  journal = {Annu. Rev. Biophys.},
  volume = {45},
  pages = {299--344},
  year = {2016},
  doi = {10.1146/annurev-biophys-032116-094545}
}

@article{hore2020,
  author = {Hore, P. J. and Ivanov, K. L. and Wasielewski, M. R.},
  title = {Spin chemistry},
  journal = {J. Chem. Phys.},
  volume = {152},
  pages = {120401},
  year = {2020},
  doi = {10.1063/5.0006547}
}

@article{zadeh2022,
  author = {Zadeh-Haghighi, H. and Simon, C.},
  title = {Radical pairs may play a role in microtubule reorganization},
  journal = {Sci. Rep.},
  volume = {12},
  pages = {6109},
  year = {2022},
  doi = {10.1038/s41598-022-10068-4}
}

@article{zadeh2023,
  author = {Zadeh-Haghighi, H. and Simon, C.},
  title = {Magnetic isotope effects: A potential testing ground for quantum biology},
  journal = {Front. Physiol.},
  volume = {14},
  pages = {1338479},
  year = {2023},
  doi = {10.3389/fphys.2023.1338479}
}

@article{zadeh2026,
  author = {Zadeh-Haghighi, H. and Siguenza, C. R. and Smith, R. P. and Simon, C. and Craddock, T. J. A.},
  title = {Tubulin polymerization dynamics are influenced by magnetic isotope effects consistent with the radical pair mechanism},
  journal = {Sci. Adv.},
  volume = {12},
  pages = {eady8317},
  year = {2026},
  doi = {10.1126/sciadv.ady8317}
}

@phdthesis{luo2022,
  author = {Luo, J.},
  title = {Spin Dynamics of Radical Pairs in Magnetic Fields},
  school = {University of Oxford},
  year = {2022},
  doi = {10.5287/ora-kk8rypgb2}
}

@article{haberkorn1976,
  author = {Haberkorn, R.},
  title = {Density matrix description of spin-selective radical pair reactions},
  journal = {Mol. Phys.},
  volume = {32},
  pages = {1491--1493},
  year = {1976},
  doi = {10.1080/00268977600102851}
}

@article{tiersch2012,
  author = {Tiersch, M. and Steiner, U. E. and Popescu, S. and Briegel, H. J.},
  title = {Open quantum system approach to the modeling of spin recombination reactions},
  journal = {J. Phys. Chem. A},
  volume = {116},
  pages = {4020--4028},
  year = {2012},
  doi = {10.1021/jp209196a}
}

@article{fay2019,
  author = {Fay, T. P. and Lindoy, L. P. and Manolopoulos, D. E.},
  title = {Electron spin relaxation in radical pairs: Beyond the {Redfield} approximation},
  journal = {J. Chem. Phys.},
  volume = {151},
  pages = {154117},
  year = {2019},
  doi = {10.1063/1.5125752}
}

@article{jordan1993,
  author = {Jordan, M. A. and Toso, R. J. and Thrower, D. and Wilson, L.},
  title = {Mechanism of mitotic block and inhibition of cell proliferation by {Taxol} at low concentrations},
  journal = {Proc. Natl. Acad. Sci. U.S.A.},
  volume = {90},
  pages = {9552--9556},
  year = {1993},
  doi = {10.1073/pnas.90.20.9552}
}

@article{derry1995,
  author = {Derry, W. B. and Wilson, L. and Jordan, M. A.},
  title = {Substoichiometric binding of {Taxol} suppresses microtubule dynamics},
  journal = {Biochemistry},
  volume = {34},
  pages = {2203--2211},
  year = {1995},
  doi = {10.1021/bi00007a014}
}

@article{zempel2010,
  author = {Zempel, H. and Thies, E. and Mandelkow, E. and Mandelkow, E.-M.},
  title = {A$\beta$ Oligomers Cause Localized Ca$^{2+}$ Elevation, Missorting of Endogenous Tau into Dendrites, Tau Phosphorylation, and Destruction of Microtubules and Spines},
  journal = {J. Neurosci.},
  volume = {30},
  pages = {11938--11950},
  year = {2010},
  doi = {10.1523/JNEUROSCI.2357-10.2010}
}

@article{brunden2010,
  author = {Brunden, K. R. and Zhang, B. and Carroll, J. and others},
  title = {Epothilone {D} improves microtubule density, axonal integrity, and cognition in a transgenic mouse model of tauopathy},
  journal = {J. Neurosci.},
  volume = {30},
  pages = {13861--13866},
  year = {2010},
  doi = {10.1523/JNEUROSCI.3059-10.2010}
}

@article{xu2021,
  author = {Xu, J. and Jarocha, L. E. and Zollitsch, T. and others},
  title = {Magnetic sensitivity of cryptochrome 4 from a migratory songbird},
  journal = {Nature},
  volume = {594},
  pages = {535--540},
  year = {2021},
  doi = {10.1038/s41586-021-03618-9}
}

@article{yoshii2009,
  author = {Yoshii, T. and Ahmad, M. and Helfrich-F\"orster, C.},
  title = {Cryptochrome mediates light-dependent magnetosensitivity of the {Drosophila} circadian clock},
  journal = {PLoS Biol.},
  volume = {7},
  pages = {e1000086},
  year = {2009},
  doi = {10.1371/journal.pbio.1000086}
}

@article{timmel1998,
  author = {Timmel, C. R. and Till, U. and Brocklehurst, B. and McLauchlan, K. A. and Hore, P. J.},
  title = {Effects of weak magnetic fields on free radical recombination reactions},
  journal = {Mol. Phys.},
  volume = {95},
  pages = {71--89},
  year = {1998},
  doi = {10.1080/00268979809483134}
}

@article{kattnig2016,
  author = {Kattnig, D. R. and Sowa, J. K. and Solov'yov, I. A. and Hore, P. J.},
  title = {Electron spin relaxation can enhance the performance of a cryptochrome-based magnetic compass sensor},
  journal = {New J. Phys.},
  volume = {18},
  pages = {063007},
  year = {2016},
  doi = {10.1088/1367-2630/18/6/063007}
}

@article{buchachenko2005,
  author = {Buchachenko, A. L. and Kouznetsov, D. A. and Orlova, M. A. and Markarian, A. A.},
  title = {Magnetic isotope effect of magnesium in phosphoglycerate kinase phosphorylation},
  journal = {Proc. Natl. Acad. Sci. U.S.A.},
  volume = {102},
  pages = {10793--10796},
  year = {2005},
  doi = {10.1073/pnas.0504876102}
}

@article{crotty2012,
  author = {Crotty, D. and Silkstone, G. and Poddar, S. and Ranson, R. and Prina-Mello, A. and Wilson, M. T. and Coey, J. M. D.},
  title = {Reexamination of magnetic isotope and field effects on adenosine triphosphate production by creatine kinase},
  journal = {Proc. Natl. Acad. Sci. U.S.A.},
  volume = {109},
  pages = {1437--1442},
  year = {2012},
  doi = {10.1073/pnas.1117840108}
}

@article{huang1985,
  author = {Huang, A. B. and Lin, C. M. and Hamel, E.},
  title = {Differential effects of magnesium on tubulin-nucleotide interactions},
  journal = {Biochim. Biophys. Acta},
  volume = {832},
  pages = {22--32},
  year = {1985},
  doi = {10.1016/0167-4838(85)90170-0}
}

@article{grover1994,
  author = {Grover, S. and Hamel, E.},
  title = {The magnesium--{GTP} interaction in microtubule assembly},
  journal = {Eur. J. Biochem.},
  volume = {222},
  pages = {163--172},
  year = {1994},
  doi = {10.1111/j.1432-1033.1994.tb18854.x}
}

@article{carlier1981,
  author  = {Carlier, M.-F. and Pantaloni, D.},
  title   = {Kinetic analysis of guanosine 5'-triphosphate hydrolysis associated with tubulin polymerization},
  journal = {Biochemistry},
  volume  = {20},
  pages   = {1918--1924},
  year    = {1981}
}

\end{document}